\documentclass[twocolumn,amsmath,trackchanges]{aastex702}

\usepackage{epsfig,graphics,subfigure,psfrag,amsmath,amssymb,amscd,ulem}
\usepackage{appendix}

\usepackage{etoolbox}
\makeatletter
\patchcmd{\@email}
  {\@@email, #2}
  {\@@email\protect\newline #2}
  {}
  {\PackageWarningNoLine{email-layout}{Could not patch AASTeX email layout}}
\makeatother

\begin{document}

\title{A Repeated X-ray Flare in the Tidal Disruption Event AT~2022dyt}

\author[0000-0001-7689-6382]{Shifeng Huang}
\affiliation{Department of Astronomy, University of Science and Technology of China, Hefei, 230026, China}
\affiliation{School of Astronomy and Space Sciences,
University of Science and Technology of China, Hefei, 230026, China}
\email[show]{sfhuang999@ustc.edu.cn}

\author[0000-0002-7152-3621]{Ning Jiang}
\affiliation{Department of Astronomy, University of Science and Technology of China, Hefei, 230026, China}
\affiliation{School of Astronomy and Space Sciences,
University of Science and Technology of China, Hefei, 230026, China}
\email[show]{jnac@ustc.edu.cn}

\author[0000-0003-1698-0835]{Chenlei Guo}
\affiliation{National Astronomical Observatories, Chinese Academy of Sciences, Beijing, 100101, China}
\affiliation{School of Astronomy and Space Sciences, University of Chinese Academy of Sciences, 19A Yuquan Road, Beijing 100049, China}
\email[]{guocl@bao.ac.cn}

\author[0000-0003-4225-5442]{Yibo~Wang}
\affiliation{Department of Astronomy, University of Science and Technology of China, Hefei, 230026, China}
\affiliation{School of Astronomy and Space Sciences,
University of Science and Technology of China, Hefei, 230026, China}
\email[]{wybustc@ustc.edu.cn}

\author[0000-0002-1517-6792]{Tinggui Wang}
\affiliation{Department of Astronomy, University of Science and Technology of China, Hefei, 230026, China}
\affiliation{School of Astronomy and Space Sciences,
University of Science and Technology of China, Hefei, 230026, China}
\affiliation{Department of Physics and Astronomy, College of Physics, Guizhou University, Guiyang 550025, People's Republic of China}
\email[show]{twang@ustc.edu.cn}

\author[0000-0001-8319-6034]{Erlin Qiao}
\affiliation{National Astronomical Observatories, Chinese Academy of Sciences, Beijing, 100101, China}
\affiliation{School of Astronomy and Space Sciences, University of Chinese Academy of Sciences, 19A Yuquan Road, Beijing 100049, China}
\email[show]{qiaoel@nao.cas.cn}

\author[0009-0009-8982-2361]{Mingjun Liu}
\affiliation{National Astronomical Observatories, Chinese Academy of Sciences, Beijing, 100101, China}
\email[]{mjliu@bao.ac.cn}

\author[0000-0003-3824-9496]{Jiazheng Zhu}
\affiliation{Department of Astronomy, University of Science and Technology of China, Hefei, 230026, China}
\affiliation{School of Astronomy and Space Sciences,
University of Science and Technology of China, Hefei, 230026, China}
\email[]{jiazheng@mail.ustc.edu.cn}

\author[0000-0002-2006-1615]{Chichuan Jin}
\affiliation{National Astronomical Observatories, Chinese Academy of Sciences, Beijing, 100101, China}
\email[]{ccjin@nao.cas.cn} 

\author[0000-0002-4562-7179]{Dongyue Li}
\affiliation{National Astronomical Observatories, Chinese Academy of Sciences, Beijing, 100101, China}
\email[]{dyli@nao.cas.cn} 

\author[0000-0003-4959-1625]{Zheyu Lin}
\affiliation{ 
Universit\'{e} Paris Cit\'{e}, CNRS, Astroparticule et Cosmologie, F-75013 Paris, France}
\email[]{zheyu.lin@apc.in2p3.fr}
\affiliation{Department of Astronomy, University of Science and Technology of China, Hefei, 230026, China}
\affiliation{School of Astronomy and Space Sciences,
University of Science and Technology of China, Hefei, 230026, China}

\author[0009-0006-8112-0187]{Mingxin Wu}
\affiliation{Department of Astronomy, University of Science and Technology of China, Hefei, 230026, China}
\affiliation{School of Astronomy and Space Sciences,
University of Science and Technology of China, Hefei, 230026, China}
\email[]{wmx112611226@mail.ustc.edu.cn} 

\author[0009-0006-4524-4414]{Lin-Na Xu}
\affiliation{Department of Astronomy, University of Science and Technology of China, Hefei, 230026, China}
\affiliation{School of Astronomy and Space Sciences,
University of Science and Technology of China, Hefei, 230026, China}
\email[]{xulinna@mail.ustc.edu.cn} 

\author[0009-0007-3464-417X]{Wenkai Li}
\affiliation{Steward Observatory and Department of Astronomy, University of Arizona, 933 North Cherry Avenue, Tucson, AZ 85721-0065, USA}
\email[]{liwenkai@arizona.edu}

\author[0000-0003-4200-4432]{Lulu Fan}
\affiliation{Department of Astronomy, University of Science and Technology of China, Hefei, 230026, China}\
\affiliation{School of Astronomy and Space Sciences, University of Science and Technology of China, Hefei, 230026, China}\
\affiliation{Department of Physics and Astronomy, College of Physics, Guizhou University, Guiyang 550025, People's Republic of China}\
\affiliation{Deep Space Exploration Laboratory, Hefei, 230026, China}\
\email[]{llfan@ustc.edu.cn}

\author[0000-0002-7660-2273]{Xu Kong}
\affiliation{Department of Astronomy, University of Science and Technology of China, Hefei, 230026, China}\
\affiliation{School of Astronomy and Space Sciences,
University of Science and Technology of China, Hefei, 230026, China}\
\affiliation{Deep Space Exploration Laboratory, Hefei, 230026, China}\
\email[]{xkong@ustc.edu.cn}\
\
\author[]{Bin Li}\
\affiliation{Purple Mountain Observatory, Chinese Academy of Sciences, Nanjing 210023, China}\
\affiliation{School of Astronomy and Space Sciences, University of Science and Technology of China, Hefei, 230026, China}\
\email[]{binli@pmo.ac.cn}\
\
\author[]{Feng Li}\
\affiliation{State Key Laboratory of Particle Detection and Electronics, University of Science and Technology of China, Hefei 230026, China}\
\email[]{phonelee@ustc.edu.cn}\
\
\author[0000-0003-3965-6931]{Jie Lin}
\affiliation{Department of Astronomy, University of Science and Technology of China, Hefei, 230026, China}
\affiliation{School of Astronomy and Space Sciences,
University of Science and Technology of China, Hefei, 230026, China}\
\email[]{linjie2019@ustc.edu.cn}\
\
\author[0000-0002-0561-7937]{Binyang Liu}\
\affiliation{Purple Mountain Observatory, Chinese Academy of Sciences, Nanjing 210023, China}\
\affiliation{School of Astronomy and Space Sciences, University of Science and Technology of China, Hefei, 230026, China}\
\email[]{byliu@pmo.ac.cn}\
\
\author[0000-0003-1617-2002]{Jian Wang}\
\affiliation{State Key Laboratory of Particle Detection and Electronics, University of Science and Technology of China, Hefei 230026, China}\
\affiliation{Deep Space Exploration Laboratory, Hefei, 230026, China}\
\email[]{wangjian@ustc.edu.cn}\
\
\author[]{Hai-ren Wang}\
\affiliation{Purple Mountain Observatory, Chinese Academy of Sciences, Nanjing 210023, China}\
\affiliation{School of Astronomy and Space Sciences, University of Science and Technology of China, Hefei, 230026, China}\
\email[]{hairenwang@pmo.ac.cn}\
\
\author[]{Ze-Lin Xu}\
\affiliation{Department of Astronomy, University of Science and Technology of China, Hefei, 230026, China}
\affiliation{School of Astronomy and Space Sciences,
University of Science and Technology of China, Hefei, 230026, China}\
\email[]{sa21022025@mail.ustc.edu.cn}\
\
\author[0000-0002-1935-8104]{Yongquan Xue}\
\affiliation{Department of Astronomy, University of Science and Technology of China, Hefei, 230026, China}
\affiliation{School of Astronomy and Space Sciences,
University of Science and Technology of China, Hefei, 230026, China}\
\email[]{xuey@ustc.edu.cn}\
\
\author[0000-0001-7768-7320]{Ji Yang}\
\affiliation{Purple Mountain Observatory, Chinese Academy of Sciences, Nanjing 210023, China}\
\affiliation{School of Astronomy and Space Sciences, University of Science and Technology of China, Hefei, 230026, China}\
\email[]{jiyang@pmo.ac.cn}\
\
\author[0000-0002-1463-9070]{Hongfei Zhang}\
\affiliation{State Key Laboratory of Particle Detection and Electronics, University of Science and Technology of China, Hefei 230026, China}\
\email[]{nghong@ustc.edu.cn}\
\
\author[0000-0003-0694-8946]{Qinfeng Zhu}\
\affiliation{Department of Astronomy, University of Science and Technology of China, Hefei, 230026, China}\
\affiliation{School of Astronomy and Space Sciences,
University of Science and Technology of China, Hefei, 230026, China}\
\email[]{zhuqf@ustc.edu.cn}

\begin{abstract}
We report a repeated X-ray flare from the tidal disruption event
(TDE) AT~2022dyt, approximately four years after its initial outburst. The initial event exhibited prominent optical and soft X-ray emission, followed by bright mid-infrared emission. The second X-ray flare reached a peak luminosity of approximately $1.92 \times 10^{43}\,\mathrm{erg\,s^{-1}}$, without significant
contemporaneous UV/optical brightening. A mid-infrared rebrightening was also observed during the second X-ray flare. The X-ray spectra show substantial cooling during the decay. A repeated partial tidal disruption or a radiation-pressure instability in the accretion disk are plausible explanations for the renewed X-ray activity. The contrasting UV/optical and X-ray behavior of the two episodes raises the possibility that some X-ray-selected TDEs without prominent UV/optical counterparts are discovered during a later episode of activity rather than at the onset of the disruption.

\end{abstract}


\section{Introduction} \label{sec:intro}

When a star passes within the tidal disruption radius of a supermassive black hole (SMBH), tidal forces can overcome its self-gravity and disrupt the star, producing a tidal disruption event (TDE). TDEs are rare, with estimated rates of $\sim10^{-5}$--$10^{-4}$ galaxy$^{-1}$ yr$^{-1}$ \citep{Stone2020,Gezari2021}. Despite their low occurrence rates, advances in wide-field time-domain surveys have enabled the discovery of over 200 confirmed and candidate TDEs over the past decade \citep{Velzen2019,Velzen2021,Gezari2021,Jiang2021,Wang2022,Hammerstein2023,Yao2023,Zhu2023,Huang2024,Yao2025,Guolo2026,Zhu2026}.

If a star on the bound orbit undergoes a grazing encounter with the SMBH, only part of its stellar mass may be stripped during pericenter passage, leaving behind a bound stellar core. The surviving remnant can return to the SMBH on subsequent orbits and be partially stripped again, giving rise to a repeated partial tidal disruption event (rpTDE). An increasing number of nuclear transients have been reported to exhibit recurrent flares years after their initial TDE-like outbursts, forming a growing population of rpTDE candidates.

These systems display diverse observational manifestations across multiple wavelengths. Repeated flares have been detected in both the optical and X-ray bands in sources such as ASASSN-14ko \citep{Payne2021,Payne2022,Payne2023,Tucker2021,Huang2023,Huang2025}, AT~2018fyk \citep{Wevers2023,Pasham2024}, and eRASSt~J045650.3-203750 \citep{Liu2023,Liu2024}. Other systems exhibit repeated activity primarily in the optical band, including IRAS~F01004-2237 \citep{Sun2024}, AT~2020vdq \citep{Somalwar2025,Bandopadhyay2024}, AT~2022dbl \citep{Lin2024,Makrygianni2025,Hinkle2024,Zhong2025}, AT~2019aalc \citep{Sniegowska2025,Veres2026}, AT~2021aeuk \citep{Bao2024,Sun2025}, AT~2022sxl \citep{Ji2025}, AT~2023adr \citep{Quintin2026,Angus2026,Lanza2026}, AT~2023uqm \citep{Wang2026}, AT~2019azh \citep{Liu2022,Yao2026}, and AT~2024pvu \citep{Yao2026,Langis2026}. Repeated X-ray flares have also been reported from RX~J133157.6-324319.7 \citep{Malyali2023} and GSN~069 \citep{Miniutti2023a,Sheng2021}, while recurrent radio flares have recently been identified in IGR~J12580+0134 \citep{Ma2026}, AT~2019ehz and AT~2019eve \citep{Velez2026}. Recent studies have revealed a continuous relation between the recurrence timescales of quasiperiodic eruptions (QPEs) and repeated nuclear transients, suggesting that these phenomena may form a broader phenomenological family spanning timescales from hours to months \citep{Huang2026}.

In this work, we report a second X-ray flare from AT~2022dyt, occurring approximately four years after its initial discovery. The source was first detected in the optical by Zwicky Transient Facility (ZTF) on 2022 February 26 and subsequently classified as a TDE at a redshift of $z=0.072$ based on its blue continuum and broad H$\alpha$ emission line \citep{Somalwar2022}. X-ray emission was detected approximately one month after the UV/optical peak. Its initial outburst was also included in the multiwavelength TDE compilation of \citet{Langis2026}, who reported both X-ray and infrared emission associated with the optical flare. Owing to its prominent mid-infrared (MIR) emission, AT~2022dyt was also included in the updated sample of Mid-infrared Outbursts in Nearby Galaxies (MIRONG) \citep{Jiang2021,Wang2022}. Our multiwavelength follow-up observations reveal no significant contemporaneous UV/optical brightening during the second X-ray flare, while MIR rebrightening is detected over the same period. These observations provide an opportunity to investigate the long-term evolution of accretion and reprocessing following a TDE. Section~\ref{sec:data} describes the observations and data reduction procedures. We present the observational results in Section~\ref{sec:results}, discuss their physical implications in Section~\ref{sec:discussion}, and summarize our conclusions in Section~\ref{sec:conclusion}. Throughout this work, we adopt a flat $\Lambda$CDM cosmology with $H_0 = 70\,\mathrm{km\,s^{-1}\,Mpc^{-1}}$, $\Omega_{\rm M}=0.3$, and $\Omega_{\Lambda}=0.7$.

\section{Observations and Data Reduction} \label{sec:data}
\subsection{Swift X-Ray Data}
During the optical outburst, AT~2022dyt was observed by \emph{Swift} on three occasions, while two additional observations were obtained during the quiescent state. We retrieved the corresponding public data (PIs: Chen, Irani, Lin, and Chakraborty) from the High Energy Astrophysics Science Archive Research Center (HEASARC). Since December 2025, we have obtained a series of additional Target of Opportunity (ToO) observations of AT~2022dyt (PI: Huang). The \emph{Swift} data were processed using \texttt{HEASoft} v6.36. For the X-Ray Telescope (XRT) data \citep{Burrows2005}, we used \texttt{xrtpipeline} and \texttt{xrtproducts} to generate the corresponding light curves and spectra. The source region was defined by a circle with a radius of $47.1^{\prime\prime}$ centered on AT~2022dyt, while the background region was defined as a nearby circle with a radius of $150^{\prime\prime}$. For the nondetections, we converted the $3\sigma$ count-rate upper limits into flux upper limits, assuming spectral shapes similar to those of the detections. We adopted count-rate-to-flux conversion factors derived from spectral fits to the detected emission: $5.2304\times10^{-11}\,\mathrm{erg\,cm^{-2}\,count^{-1}}$ for the first X-ray flare and $4.0407\times10^{-11}\,\mathrm{erg\,cm^{-2}\,count^{-1}}$ for the second X-ray flare and the low state preceding it.

\subsection{Einstein Probe Data}
We also triggered several ToO observations of \emph{Einstein Probe} \citep[EP;][]{Yuan2025} since 2026 (PI: Wang). The source was also observed on four occasions as part of EP's routine monitoring program. Data from the Follow-up X-ray Telescope (FXT) were processed with the Follow-up X-ray Telescope Data Analysis Software (\texttt{FXTDAS v1.30}). We used \texttt{fxtchain} to process the FXT data and extracted the corresponding light curves and spectra. The source region was defined as a circular region with a radius of $60^{\prime\prime}$ centered on the target, while the background region was defined as a nearby circular region with a radius of $200^{\prime\prime}$.

\subsection{XMM-Newton Data}
We triggered a ToO observation with \emph{XMM-Newton} (ObsID: 0974792001), which was performed on MJD 61162. The data were reduced using the \texttt{XMM-Newton Science Analysis System} (\texttt{SAS}) v22.1. We generated the calibration index file using \texttt{cifbuild} and processed the observation data files with \texttt{odfingest}. We then used \texttt{xmmextractor} to extract the light curves and spectra.

\subsection{Swift UV/Optical Photometry}

The data of the UV/Optical Telescope \citep[UVOT;][]{Roming2005} were first processed using \texttt{uvotimsum} to stack the images, followed by \texttt{uvotsource} to perform aperture photometry and extract the photometric measurements. The source and background regions were defined as circular apertures with radii of $10^{\prime\prime}$ and $30^{\prime\prime}$, respectively. We obtained the Galactic reddening of $E(B-V)=0.023$ from the dust maps of \citet{Schlafly2011} using the online tool\footnote{\url{https://irsa.ipac.caltech.edu/applications/DUST/}}. We then applied the Galactic extinction corrections following the extinction law of \citet{Cardelli1989}. We adopted the flux measured during the low state at MJD 60587 as an estimate of the host-galaxy contribution and subtracted it from the UVOT fluxes in the corresponding filters. 

\subsection{Ground-based Optical Photometry}

Data from the ZTF \citep{Masci2019,Bellm2019,Graham2019} were retrieved from Forced Photometry Service \citep{Masci2023}.

We collected host-subtracted $c$ and $o$ bands data from Forced Photometry Service of the Asteroid Terrestrial Impact Last Alert System (ATLAS; \citealt{ATLAS}).

AT~2022dyt was observed by the Wide Field Survey Telescope \citep[WFST;][]{WangT2023} as part of the Wide-field Survey (WFS). A reference image was constructed by co-adding individual exposures, and differential photometric measurements were obtained using the WFST data reduction pipeline \citep{WFST_pipe, Lin2025}.

\subsection{Infrared Photometry}
We retrieved the public single-exposure photometric data from the Near-Earth Object Wide-field Infrared Survey Explorer (NEOWISE; \citealt{Mainzer2011,Mainzer2014,https://doi.org/10.26131/irsa144}) survey through the NASA/IPAC Infrared Science Archive (IRSA)\footnote{\url{https://irsa.ipac.caltech.edu/frontpage/}}. The source exhibited no significant MIR variability before MJD 59500. We therefore assumed that the emission during this period was dominated by the host galaxy and adopted the mean flux in each band as the host-galaxy contribution. We subtracted this baseline flux from the observed fluxes in the W1 and W2 bands and converted the resulting host-subtracted fluxes to AB magnitudes.  

We retrieved the Spectro-Photometer for the History of the Universe, Epoch of Reionization, and Ices Explorer \citep[SPHEREx;][]{Bock2026} data and derived synthetic photometry in the WISE W1 and W2 bands by convolving the SPHEREx spectra with the corresponding WISE filter transmission curves. We subtracted the host-galaxy fluxes measured by WISE from the corresponding SPHEREx fluxes and converted the host-subtracted flux densities to AB magnitudes.

\subsection{Spectroscopic Observation} 
\begin{figure*}[htb]
\centering
\includegraphics[width=0.7\textwidth]{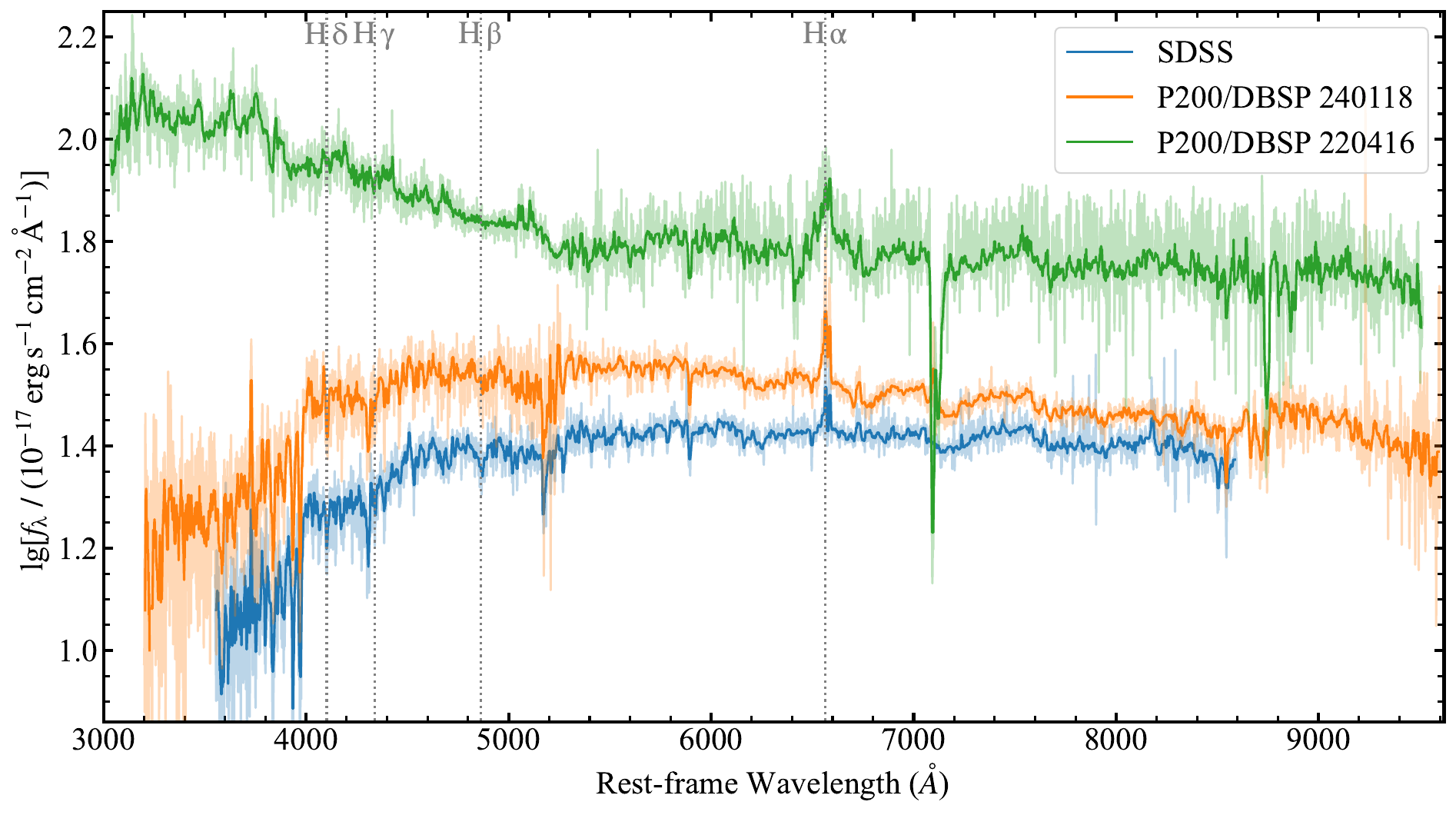}
\caption{Optical spectra of AT2022dyt. The instruments and observation dates are indicated in the legend. Each spectrum was smoothed for clarity, with the original data shown in a corresponding lighter color. Vertical gray dotted lines mark the positions of the Balmer emission lines. }
\label{fig:spec}
\end{figure*}

Three spectra were obtained for AT2022dyt: an archival spectrum taken before the optical outburst from the Sloan Digital Sky Survey (SDSS;~\citealt{York2000}); a public spectrum on the TNS website taken with the Double Spectrograph (DBSP;~\citealt{Oke1982}) mounted on the Hale 200-inch telescope at Palomar Observatory (P200); and one obtained by us as part of the spectroscopic follow-up campaign for MIRONG~\citep{Wang2022} using the P200/DBSP. Our spectrum was taken on 2024-01-18, about 2 years after the optical outburst. The observation used the D55 dichroic, the 600/4000 grating for the blue camera, and the 316/7500 grating for the red arm. A total exposure of 1600 s was achieved at a slit width of 1.5$^{\prime \prime}$. The data were reduced with the Python package {\tt Pypeit}~\citep{Prochaska2020a,Prochaska2020b}, which can largely automate the standard reduction procedure for long-slit spectra. The flux calibration uses a standard star from the same night. All three spectra are shown in Figure~\ref{fig:spec}. For our latest spectrum, there is still a weak intermediate broad H$\alpha$ component.

Using the pre-outburst SDSS spectrum, we measured the stellar velocity dispersion with the Python implementation of {\tt pPXF} (penalized pixel fitting), which performs full-spectrum fitting to extract stellar and gas kinematics and characterize stellar populations~\citep{Cappellari2004,Cappellari2017}. We adopted the E-MILES stellar population library~\citep{Vazdekis2010,Vazdekis2016} and fitted the rest-frame wavelength range of 5030--5600 $\rm \AA$, which includes prominent absorption features from $\rm Mg\,\textsc{i}$, $\rm Fe\,\textsc{i}$, $\rm Ca\,\textsc{i}$, and $\rm Cr\,\textsc{i}$. The measured stellar velocity dispersion is $\sigma_*=118\pm11\,\rm km\,s^{-1}$. Using the $M_{\rm BH}$--$\sigma_*$ relation for early-type galaxies from~\citet{McConnell2013}, we estimate a black hole mass of $M_{\rm BH}=10^{7.20^{+0.54}_{-0.56}}\,M_\odot$.\footnote{The uncertainty is estimated by linearly adding the intrinsic scatter in the relation and the uncertainty from the velocity-dispersion measurement.}

\section{Results}\label{sec:results}
\subsection{Multiwavelength Light Curves}

Following its discovery by ZTF, AT~2022dyt showed a rapid optical rise and reached its peak on MJD 59671, with $g=18.9\pm0.05$ mag and $r=18.9\pm0.04$ mag. About 40 days after the optical peak, the optical emission had faded substantially, with no significant signal detected (Figure~\ref{fig:bb_fit}). During the 2022 outburst, the source was observed three times by Swift/XRT. On MJD 59698, with an exposure time of $\sim1900$ s, Swift/XRT yielded an upper limit flux of $2.97\times10^{-13}\rm\,erg\,s^{-1}\,cm^{-2}$. The first significant X-ray detection was obtained on MJD 59705, with a flux of $(2.41\pm1.10)\times10^{-13}\rm\,erg\,s^{-1}\,cm^{-2}$. The X-ray flux subsequently increased to $(8.05\pm1.99)\times10^{-13}\rm\,erg\,s^{-1}\,cm^{-2}$ on MJD 59712, corresponding to a luminosity of $(1.02\pm0.25)\times10^{43}\rm\,erg\,s^{-1}$. However, Swift/XRT did not continuously monitor the subsequent evolution of the 2022 X-ray outburst. Two additional observations obtained in October 2024 and June 2025 resulted in upper limits of $1.65\times10^{-13}\rm\,erg\,s^{-1}\,cm^{-2}$ and $1.82\times10^{-13}\rm\,erg\,s^{-1}\,cm^{-2}$, respectively. 

Following the optical peak, the source also exhibited bright MIR emission. WISE first detected significant MIR variability on MJD 59690, with magnitudes of $W1=17.20\pm0.04$ mag and $W2=17.42\pm0.06$ mag. The MIR emission subsequently brightened, reaching peak magnitudes of $W1=16.90\pm0.03$ mag and $W2=16.76\pm0.04$ mag on MJD 59898, respectively, before gradually fading. The near-simultaneous emission across the MIR, optical, and X-ray bands was reported by \cite{Langis2026}. In 2025, SPHEREx observations revealed renewed MIR brightening. On MJD 60994, the source had magnitudes of $W1=16.77\pm0.04$ mag and $W2=16.58\pm0.04$ mag, brightening to $W1=16.46\pm0.03$ mag and $W2=16.22\pm0.03$ mag by MJD 61162. The SPHEREx observations reveal a rising MIR trend during
the second X-ray flare, but the available temporal sampling does not establish whether the onset of the MIR brightening precedes or follows that of the X-ray flare.

\begin{figure*}[htb]
\centering
\includegraphics[width=\textwidth]{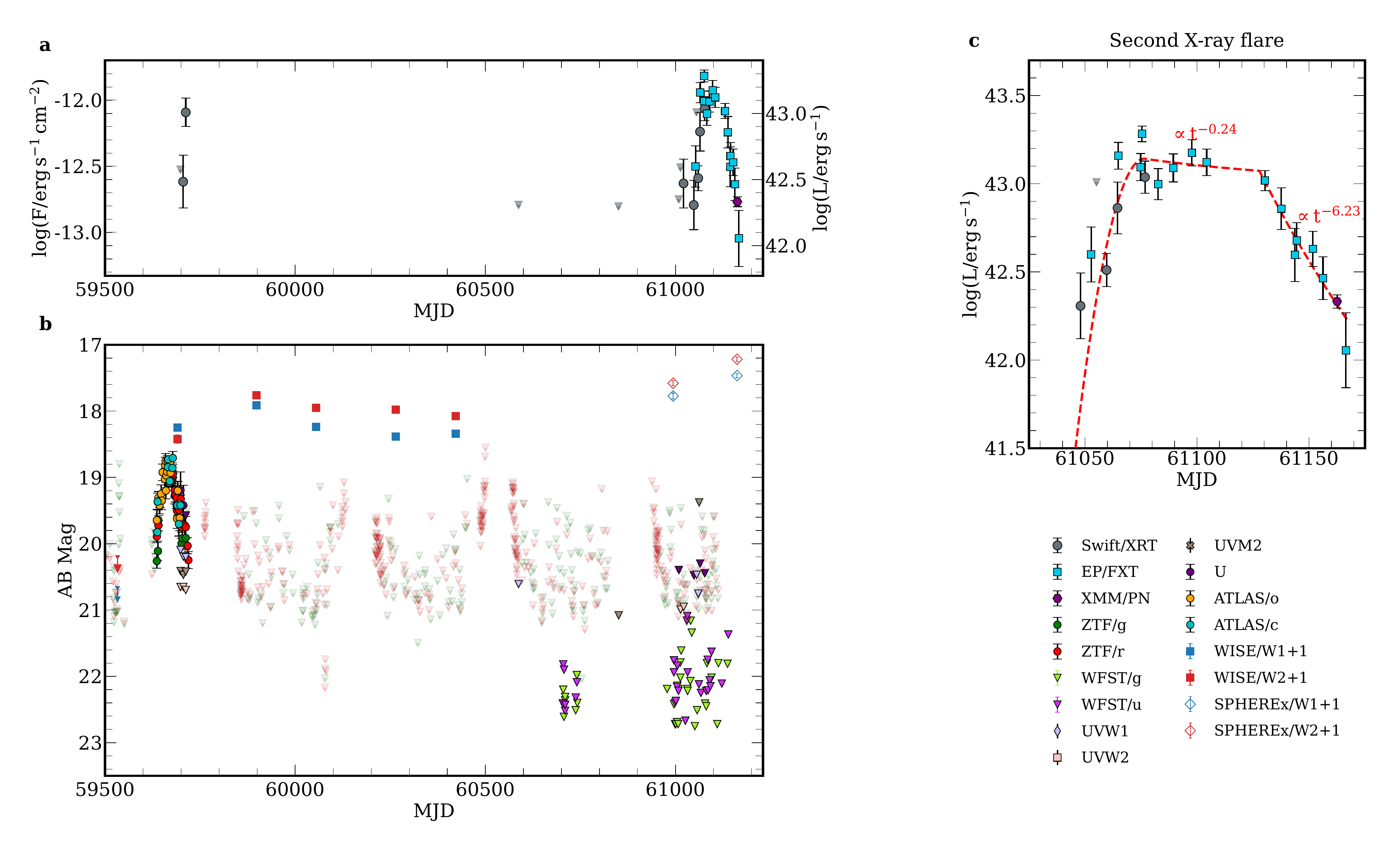}
\caption{Multiwavelength light curves of AT~2022dyt.
Panel~a shows the X-ray light curve (0.3--10.0~keV) obtained
with Swift/XRT, EP/FXT, and XMM-Newton/EPIC-pn. Panel~b shows the host-subtracted UV, optical, and mid-infrared light curves obtained with Swift/UVOT, ZTF, WFST, ATLAS, WISE, and SPHEREx. Downward triangles indicate 3-$\sigma$ upper limits. Panel~c shows an expanded view of the second X-ray flare. The red dashed curve shows a continuous three-segment model
comprising a Gaussian rise, a power-law plateau, and a power-law decline. The power-law indices are annotated. }
\label{fig:mw}
\end{figure*}

The first two observations in our late-2025 Swift ToO campaign yielded no significant X-ray detections. We checked the stacked EP/WXT data obtained before the start of this campaign and found no significant signal at the source position, with a flux upper limit of approximately $1\times10^{-12}\ {\rm erg\,s^{-1}\,cm^{-2}}$. The source was detected in the third observation, obtained on MJD 61021 with an exposure time of 2683 s, with an unabsorbed flux of $(2.34\pm0.99)\times10^{-13}\rm\,erg\,s^{-1}\,cm^{-2}$, corresponding to a luminosity of $(2.96\pm1.26)\times10^{42}\rm\,erg\,s^{-1}$. The X-ray emission subsequently continued to rise, reaching a peak flux of $(1.52\pm0.16)\times10^{-12}\rm\,erg\,s^{-1}\,cm^{-2}$ on MJD 61075, corresponding to a luminosity of $(1.92\pm0.20)\times10^{43}\rm\,erg\,s^{-1}$. Following the peak, the X-ray emission remained on a slowly declining plateau for more than 40 days. After approximately MJD 61130, the light curve entered a rapid decay phase, following $L_{\rm X}\propto t^{-6.23}$. By MJD 61166, FXT measured a luminosity of $(1.14\pm0.55)\times10^{42}\rm\,erg\,s^{-1}$. Despite the renewed X-ray activity, no significant variability was detected in the optical bands during our deep WFST and ZTF monitoring. At MJD 59712, the simultaneous ZTF and X-ray observations yielded a luminosity ratio of $(\nu L_\nu)_g/L_{\rm X}\approx0.31$ ($g_{\rm ZTF}=19.9$ mag). This epoch corresponds to the highest observed X-ray luminosity during the sampled rise of the first flare, whose actual peak was not covered. For the second X-ray flare, combining the observed X-ray peak at MJD 61075 ($L_{\rm X}=1.92\times10^{43}\ {\rm erg\,s^{-1}}$) with the nearby WFST observation at MJD 61077 ($g_{\rm WFST}=22.4$ mag) gives $(\nu L_\nu)_g/L_{\rm X}\lesssim0.017$, approximately 18 times lower than the first-epoch ratio. The multiwavelength light curves are shown in Figure~\ref{fig:mw}. In addition, the XMM-Newton light curve revealed short-timescale variability in the soft X-ray band; details are presented in Appendix~\ref{sec:xmmlc} and Figure~\ref{fig:pnlc}.

\subsection{X-Ray Spectral Fitting}

\begin{figure}[htb]
  \centering
  \includegraphics[width=0.47\textwidth]{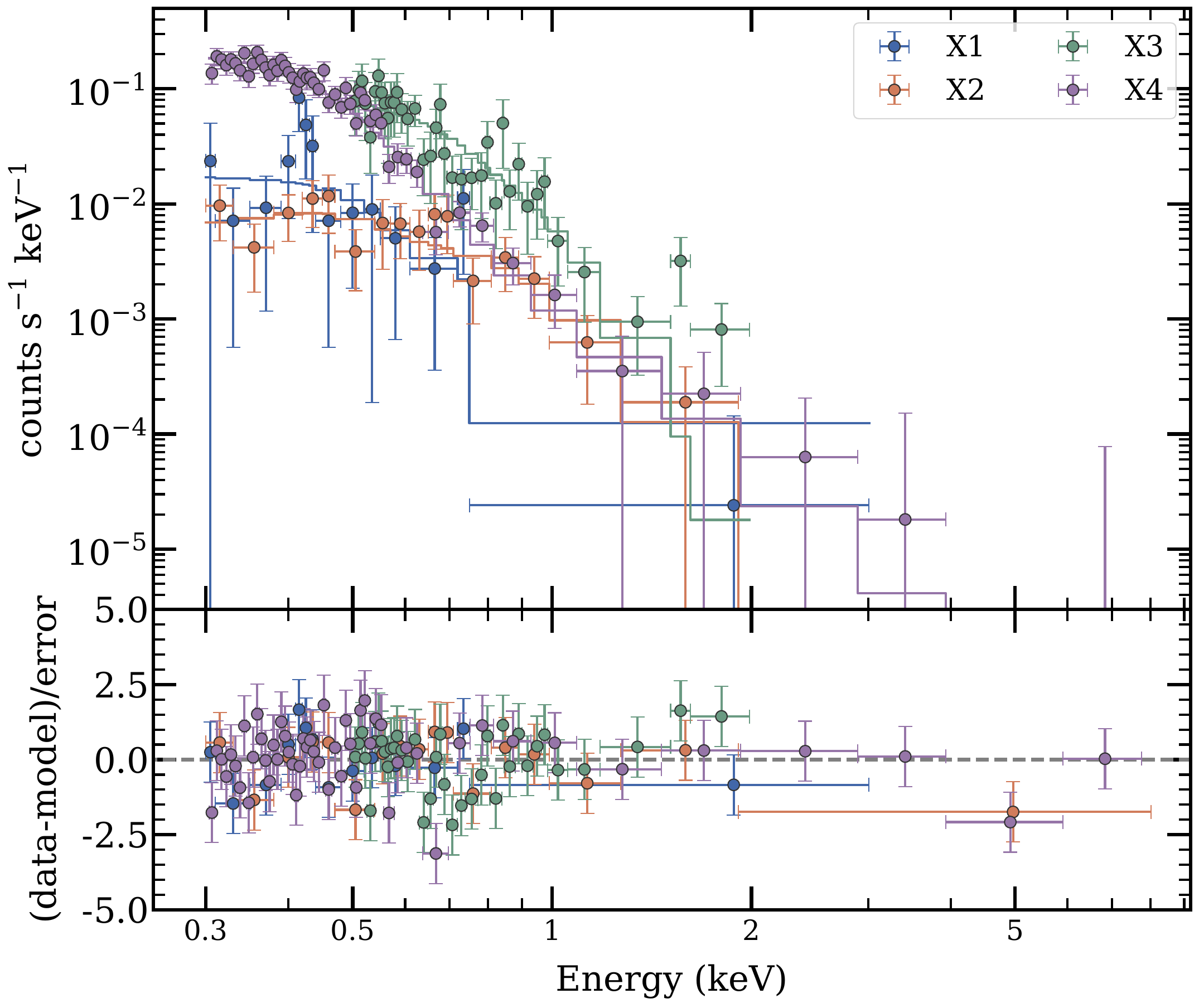}
  \caption{Spectral fitting results. Spectra X1, X2 and X3 were fitted by the model \texttt{tbabs*zashift*diskbb}. The spectrum X4 was fitted by \texttt{tbabs*zashift*compbb}. }\label{fig:xspec}
\end{figure}

We separately stacked the X-ray data from the two flares and performed spectral fitting using \texttt{XSPEC v12.15.1} \citep{arnaud1996}. The Galactic hydrogen column density was fixed at $N_{\rm H}=2.29\times10^{20}\,\rm cm^{-2}$ \citep{HI4PI2016}. For the stacked spectrum (X1) from the first flare, with an effective exposure time of 5437~s, we first adopted a \texttt{tbabs*zashift*powerlaw} model and obtained a photon index of $\Gamma=5.14^{+1.37}_{-0.93}$ (C-stat/dof $=17.33/12$). We also fitted the spectrum with a \texttt{tbabs*zashift*diskbb} model, yielding an inner disk temperature of $k T_{\rm in}=100.27^{+35.95}_{-27.82}\,\rm eV$ (C-stat/dof $=14.30/12$). The spectral fitting results are shown in Figure~\ref{fig:xspec}.

For the second flare, we divided the X-ray light curve into rising, peak, and decay phases and combined the spectra obtained during each phase. For the rising phase, we stacked the Swift/XRT spectra from ObsIDs: 00015142006--00015142014 together with the corresponding observations from the same phase, obtaining the spectrum X2 with an effective exposure time of 18.28~ks. We first fitted X2 with a \texttt{tbabs*zashift*powerlaw} model and obtained $\Gamma=3.90^{+0.51}_{-0.47}$ (C-stat/dof $=18.03/15$). Using a \texttt{tbabs*zashift*diskbb} model instead yielded $k T_{\rm in}=167.29^{+33.33}_{-27.16}\,\rm eV$ (C-stat/dof $=11.11/15$).

For the spectrum near the X-ray peak (X3), with an effective exposure time of 8538~s, the \texttt{tbabs*zashift*powerlaw} model yielded $\Gamma=5.82^{+0.57}_{-0.53}$ (C-stat/dof $=30.48/36$). Fitting with \texttt{tbabs*zashift*diskbb} instead gave $k T_{\rm in}=121.03^{+15.99}_{-13.36}\,\rm eV$ (C-stat/dof $=41.06/36$). Thus, for X3, the power-law model provides a lower C-statistic than the diskbb model.

The source was also observed by XMM-Newton during the decay phase. We used the XMM-Newton/EPIC-pn spectrum (X4), with an exposure time of $\sim40$~ks, to investigate the spectral properties of the source during the late-time decay. The pn spectrum was grouped to a minimum of 20 counts per bin using \texttt{grppha}. We first fitted X4 with a \texttt{tbabs*zashift*powerlaw} model and obtained $\Gamma=6.4\pm0.2$ ($\chi^2$/dof $=84.55/52$). Given the very soft X-ray spectrum, we then adopted a \texttt{tbabs*zashift*diskbb} model, yielding $kT_{\rm in}=72.01^{+3.26}_{-3.18}\,\rm eV$ ($\chi^2$/dof $=61.99/52$). To further improve the spectral description, we adopted a \texttt{tbabs*zashift(diskbb+powerlaw)} model, which yielded $kT_{\rm in}=68.57^{+4.23}_{-4.75}\,\rm eV$ and $\Gamma=3.4^{+2.08}_{-1.67}$ ($\chi^2$/dof $=55.63/50$). We also tested a \texttt{tbabs*zashift*compbb} model, with the electron temperature fixed at 20 keV. The fit yielded a blackbody temperature of $56.65^{+3.33}_{-3.26}\,\rm eV$ and an optical depth of $\tau=0.09^{+0.03}_{-0.04}$ ($\chi^2$/dof $=53.81/51$). The spectral-fitting results are summarized in Table~\ref{tab:xspec_fit}.

\begin{figure}[htb]
  \centering
  \includegraphics[width=0.47\textwidth]{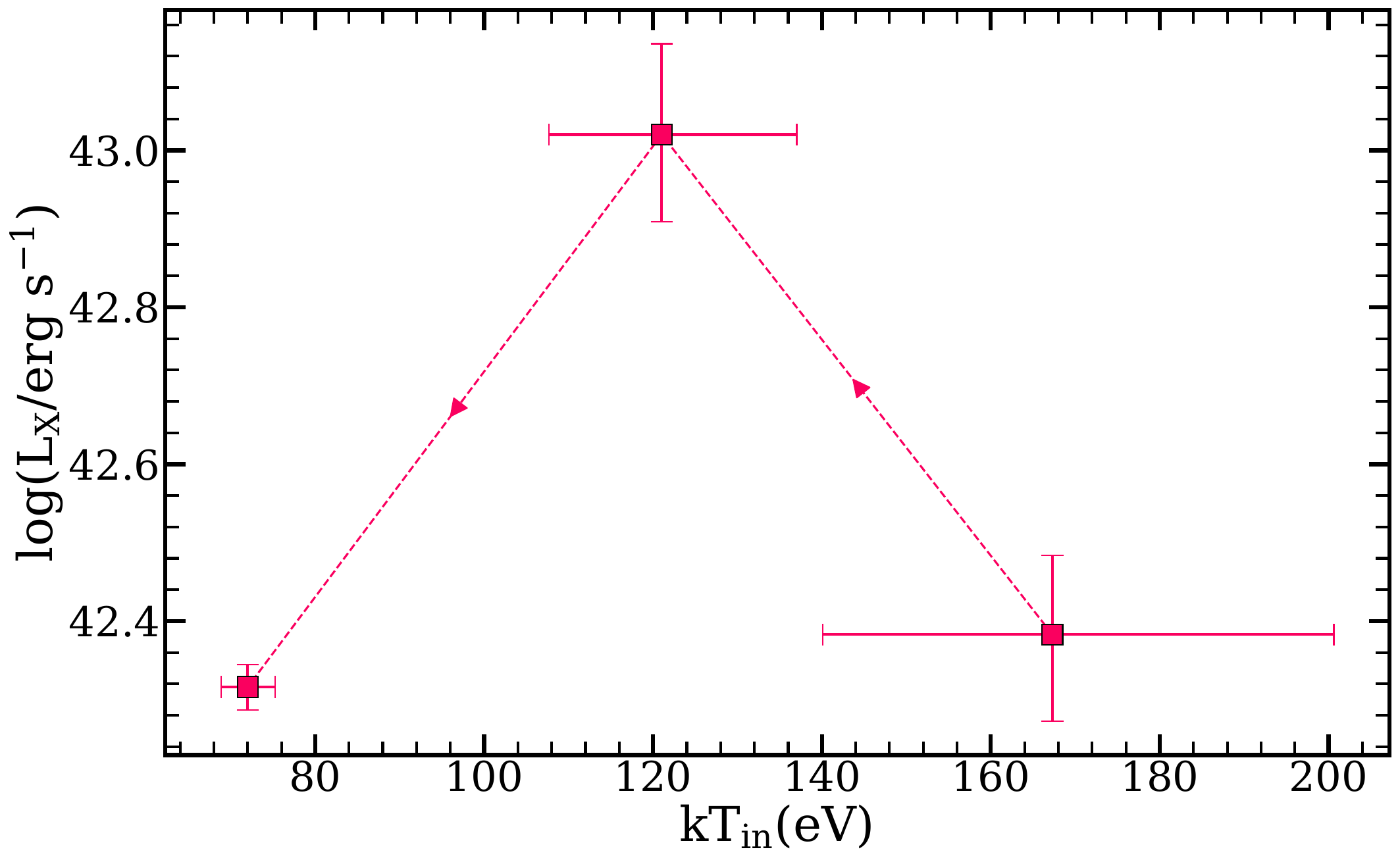}
  \caption{Evolution of the \texttt{diskbb} temperature and the 0.3–10.0 keV luminosity during the second flare. The temperature and luminosity were derived through spectral fitting with model \texttt{tbabs*zashift*diskbb}.}\label{fig:kT_Lx}
\end{figure}

The spectral fitting reveals a clear evolution of the inner disk temperature with X-ray luminosity during the second flare. As the X-ray luminosity increased from the rising phase to the peak, $kT_{\rm in}$ decreased from $167.29$ eV to $121.03$ eV. During the subsequent decay, the temperature decreased further to $72.01$ eV as the X-ray emission became fainter. The evolution of $kT_{\rm in}$ with X-ray luminosity is shown in Figure~\ref{fig:kT_Lx}.

\begin{deluxetable*}{ccccccccccc}
\tablenum{1}
\tablecaption{Spectral fitting results\label{tab:xspec_fit}}
\tablewidth{0pt}
\tabletypesize{\scriptsize}

\tablehead{
\colhead{Spectrum} &
\multicolumn{2}{c}{\texttt{powerlaw}} &
\multicolumn{2}{c}{\texttt{diskbb}} & \multicolumn{3}{c}{\texttt{diskbb+powerlaw}} &
\multicolumn{3}{c}{\texttt{compbb}} \\
\cline{2-3}\cline{4-5}\cline{6-8}\cline{9-11}
&
\colhead{$\Gamma$} &
\colhead{Statistic/dof} &
\colhead{$k T_{\rm in}$ (eV)} &
\colhead{Statistic/dof} &
\colhead{$k T_{\rm in}$ (eV)} & 
\colhead{$\Gamma$} &
\colhead{Statistic/dof} &
\colhead{$k T_{\rm bb}$ (eV)} &
\colhead{$\tau$} &
\colhead{Statistic/dof}
}

\decimalcolnumbers
\startdata
X1 & $5.14^{+1.37}_{-0.93}$ & 17.33/12 & $100.27^{+35.95}_{-27.82}$ & 14.30/12 & \nodata & \nodata & \nodata & \nodata & \nodata & \nodata \\
X2 & $3.90^{+0.51}_{-0.47}$ & 18.03/15 & $167.29^{+33.33}_{-27.16}$ & 11.11/15 & \nodata & \nodata & \nodata & \nodata & \nodata & \nodata \\
X3 & $5.82^{+0.57}_{-0.53}$ & 30.48/36 & $121.03^{+15.99}_{-13.36}$ & 41.06/36 & \nodata & \nodata & \nodata & \nodata & \nodata & \nodata \\ 
X4 & $6.4\pm0.2$ & 84.55/52 & $72.01^{+3.26}_{-3.18}$ & 61.99/52 & $68.57^{+4.23}_{-4.75}$ & $3.4^{+2.08}_{-1.67}$ & 55.63/50 &
$56.65^{+3.33}_{-3.26}$ &
$0.09^{+0.03}_{-0.04}$ &
53.81/51 \\
\enddata

\tablecomments{
Columns (2) and (4) list the photon index and inner disk temperature obtained from fits with the single-component \texttt{powerlaw} and \texttt{diskbb} models, respectively. Columns (6) and (7) list the inner disk temperature and photon index obtained from fits with the combined \texttt{diskbb+powerlaw} model. Columns (9) and (10) list the seed-photon temperature and plasma optical depth obtained from fits with the \texttt{compbb} model. Columns (3), (5), (8), and (11) give the fit statistics and corresponding degrees of freedom (dof). Spectra X1–X3 were fitted using the C-statistic, whereas spectrum X4 was fitted using the $\chi^2$ statistic.
}
\end{deluxetable*}

\section{Discussion}\label{sec:discussion}

Repeated flares are not uncommon in TDEs, with many reported events exhibiting recurrent activity in the optical bands or delayed X-ray flares following the initial optical outburst. In AT~2022dyt, however, we detect a repeated X-ray flare without significant accompanying activity in the UV/optical bands. Such behavior has rarely been reported in TDEs. In the following, we explore possible mechanisms for the repeated X-ray flare in AT~2022dyt, focusing on two scenarios: an rpTDE and radiation-pressure instability in the accretion disk.

\subsection{Can an rpTDE produce the second X-ray flare?}
In the rpTDE scenario, the surviving stellar remnant returns to the vicinity of the SMBH and undergoes repeated partial tidal stripping, producing recurrent episodes of mass fallback and accretion. A representative example is AT~2022dbl, which has been identified as an rpTDE based on TDE-like emission lines detected in the optical spectra during two separate flares \citep{Lin2024,Makrygianni2025}. In principle, a similar mechanism could produce the repeated X-ray flare observed in AT~2022dyt. However, fitting the declining phase of its second X-ray flare (Figure~\ref{fig:mw}) yields an approximate decay of $L_{\rm X}\propto t^{-6}$, substantially steeper than the canonical fallback scaling of $t^{-5/3}$ for full TDEs \citep{Phinney1989} and the asymptotic scaling of $t^{-9/4}$ predicted for partial TDEs \citep{Coughlin2019b}.

A distinctive feature of the second X-ray flare in AT~2022dyt is the absence of significant contemporaneous UV/optical brightening. Nevertheless, the renewed MIR brightening observed over the same period is consistent with renewed dust heating, potentially associated with the second episode of accretion activity. However, the sparse temporal sampling prevents a firm association with the second X-ray flare, and a delayed dust response to the initial outburst cannot be excluded. Integrating the bolometric luminosity of the dust blackbody component inferred from the WISE data over MJD~59690--60422 yields an infrared radiated energy of $4.6 \times 10^{50}\,\mathrm{erg}$. This represents a lower limit on the total infrared radiated energy, as the infrared flare had not yet ended by the last WISE epoch. This interval precedes the second X-ray flare and therefore characterizes the MIR emission following the initial outburst, rather than the renewed MIR activity observed by SPHEREx. We estimate an X-ray radiated energy of $9.1 \times 10^{49}\,\mathrm{erg}$ for the second X-ray flare. For the first flare, we fit a blackbody model to the ATLAS and ZTF photometry and extrapolate the fitted spectrum to obtain the bolometric thermal luminosity. Integrating this luminosity over the duration of the first flare yields a radiated energy of $5.54 \times 10^{49}\,\mathrm{erg}$. The first-flare estimate thus represents the bolometric energy of the fitted thermal component, whereas the X-ray estimate for the second flare is restricted to the observed X-ray band. These estimates therefore do not directly establish the relative total radiated energies of the two episodes.

If the second X-ray flare is produced by an rpTDE, its distinct multiwavelength appearance requires the emission and reprocessing conditions to differ substantially from those during the first flare. During the first flare, the observed UV/optical emission could be produced by stream--stream collisions \citep{Piran2015} and/or reprocessing of soft X-ray photons by surrounding material \citep{Metzger2016,Roth2016,Dai2018}. The soft X-ray emission would become observable only after the inner accretion disk had formed and any obscuring material along the line of sight had become sufficiently optically thin. During the second X-ray flare, a lower accretion rate may have driven a much weaker outflow, supplying insufficient material to sustain an extended, optically thick reprocessing envelope. Consequently, radiation from the inner accretion flow would have been reprocessed less efficiently, allowing the second flare to appear predominantly in X-rays without a detectable UV/optical counterpart. An rpTDE therefore remains a possible explanation if the subsequent disruption produced a weaker outflow and less efficient UV/optical reprocessing, potentially as a consequence of a lower accretion rate than during the initial event.

\subsection{Can radiation-pressure instability in the disk produce the second X-ray flare?}
\begin{figure}[htb]
  \centering
  \includegraphics[width=0.48\textwidth]{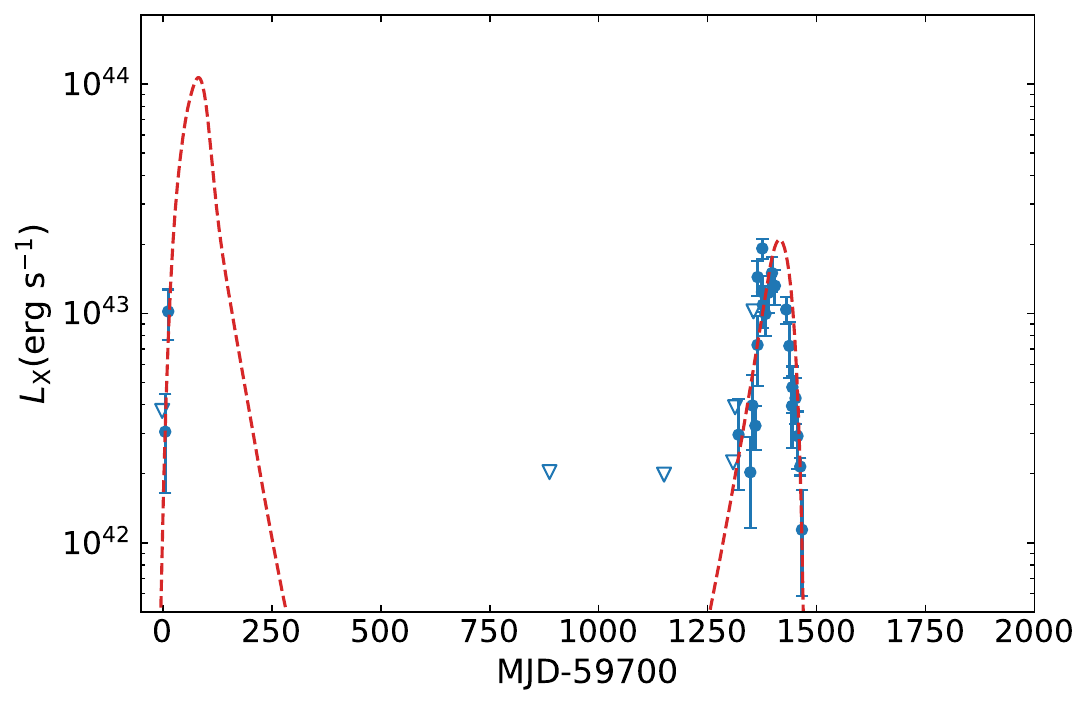}
  \caption{Soft X-ray light curve of the radiation pressure instability model for AT~2022dyt. The blue points and triangles (upper limits) show the observed $0.3-10.0\,\rm{keV}$ light curve. The red dashed line is the theoretical light curve calculated with the time-dependent disk model.  }\label{fig:RPI_X_ray}
\end{figure}

The time-dependent accretion disks in TDEs are predicted to undergo radiation-pressure instability as the fallback rate declines into a range near and below the Eddington accretion rate \citep{Shen2014, Piro2025, Guo2026a, Guo2026b}. In this scenario, the radiation-pressure-dominated thin disk is thermally and viscously unstable \citep{LE1974, Shakura_Sunyaev1976}, leading to runaway heating and cooling, which in turn produce oscillations in the light curves \citep{Janiuk2002, Janiuk_2015, Sniegowska2023}. We find that the second X-ray flare can be reproduced by the radiation-pressure instability, as shown in Figure \ref{fig:RPI_X_ray}. The red dashed line is the theoretical $0.3-10.0\,\rm{keV}$ light curve calculated based on the time-dependent disk model proposed in \citet{Guo2026b}. We adopt $M_{\rm{BH}}=10^{7}M_{\odot}$, $M_{\star}=M_{\odot}$ ($R_{\star}=R_{\odot}$), an impact parameter $\beta=1.85$, a viscous parameter $\alpha=0.0036$, a modified viscosity prescription index $\mu=0.89$, and a wind parameter $f_{\rm{w}}=0.5$. This light curve is obtained by integrating the multicolor blackbody spectrum of the disk over the $0.3-10.0\,\rm{keV}$ band at each time step, with a color correction factor calculated following \citet{Done2012}.  

The rise of the first flare in the red dashed light curve is caused by the initial rise of the fallback rate. When the light curve reaches the peak at about $80\,\rm{days}$, the radiation-pressure instability occurs, causing a drop in the disk temperature, and the corresponding light curve quickly declines in the following $200\,\rm{days}$. The bright UV/optical emission during the first X-ray flare could be produced by the absorption of soft X-ray photons and their reprocessing into UV/optical radiation within an extended, optically thick envelope formed by stellar debris collisions \citep{Jiang2016,HuangX2026} and outflows driven by super-Eddington accretion \citep{Dai2018,Qiao2025}. After the first flare, the disk remains in the low state until about $1250\,\rm{days}$, when the radiation-pressure instability triggers the second flare in the light curve. By this time, the photosphere has receded to a smaller radius, allowing the second X-ray flare to be detected. 

The small $\alpha$ adopted in the calculation of the time-dependent disk is constrained by the long interval between the first and second flares. With such a small $\alpha$, the disk spreading effect could be insignificant, leading to a faint optical emission in the late times. The time-dependent disk model yields peak optical magnitudes of 23.7 mag in g-band and 24.3 mag in r-band during the second flare, corresponding to fluxes well below the upper limit shown in the panel b of Figure~\ref{fig:mw}. This is consistent with the non-detection of an optical counterpart during the second X-ray flare. 

The long-term evolution of the time-dependent disk model shows that the disk will remain in the low state after the second X-ray flare. This is again due to the small $\alpha$ inferred here. Together with the low mass fallback rate at the late times, this makes the mass accumulation too slow to trigger another flare before the mass fallback rate eventually leaves the unstable region of the S-shaped curve (see e.g. Figure B1 in \citet{Guo2026a}). Future observations are required to better constrain the model.

\subsection{Other Possibilities}
Several TDEs have exhibited QPEs following their initial UV/optical outbursts, including AT~2019qiz, AT~2022upj and eRASSt~J234402.9$-$352640 \citep{Nicholl2024,Chakraborty2025,Baldini2026}. \citet{Jiang2025} proposed that QPEs arise from TDEs occurring shortly after an AGN has faded, such that relics of the former AGN phase can flag promising QPE hosts. One such relic is the remnant dusty torus, which, when illuminated by a subsequent TDE, produces a luminous MIR echo. Indeed, luminous MIR echoes, with dust covering factors an order of magnitude higher than those of normal optical TDEs, are ubiquitous among TDE--QPE systems, whose QPEs emerged two to five years after the TDE peaks (\citealt{Wu2025,Jiang2026Embers2}). AT~2022dyt exhibits a similarly luminous echo, which peaked $\sim$230 days after the optical peak and radiated $\sim$8 times the observed UV/optical energy of the first flare, pointing to a remnant torus around its SMBH. Moreover, the source has now reached a comparable post-peak stage, making it a promising target for QPE searches. However, the XMM-Newton light curve shows only modest short-timescale variability without high-contrast eruptions, and the second X-ray flare lasts several months, far longer than individual QPEs. We therefore do not interpret the repeated flare itself as a QPE, although QPEs superposed on it cannot be excluded, since the $\sim$40\,ks XMM-Newton exposure is comparable to the recurrence times expected for $M_\bullet\sim10^{7.2}\,M_\odot$. Uninterrupted X-ray monitoring over several days is needed to test this possibility.

Another possible mechanism for the repeated X-ray flare is an evolving warped accretion disk. Lense--Thirring torques can produce a warped configuration whose subsequent evolution reveals the initially obscured inner X-ray emitting region, leading to delayed X-ray brightening \citep{Mummery2026}. However, the rapid X-ray rise in AT~2022dyt appears substantially faster than the rise illustrated in their fiducial model, raising questions about whether warp evolution can account for the renewed flare. Since the unveiling timescale depends on the disk parameters and viewing geometry, this difference alone does not rule out the mechanism. Source-specific modeling would be needed to assess whether it can reproduce both the rapid rise and the distinct multiwavelength properties and spectral evolution of the two flares.

In previous studies, unusual soft X-ray variability has been interpreted as possible evidence for TDEs occurring in SMBH binaries \citep{Liu2014,Shu2020,Huang2021,Huang2022,HuangM2026}. In such systems, the companion SMBH can perturb the returning stellar debris, interrupting and subsequently restoring the fallback flow, while accretion of debris onto either black hole may produce additional flaring activity \citep{Chen2008,Chen2009,Liu2009,Coughlin2017,Coughlin2019}. However, AT~2022dyt shows neither clear, abrupt interruptions followed by recovery in its X-ray light curve nor double-peaked emission lines that could provide supporting, albeit non-unique, evidence for an SMBH binary. In the absence of these signatures or other independent evidence for a binary, the recurrent soft X-ray flares alone are insufficient to establish an SMBH binary origin. We therefore regard this scenario as a possible but unconfirmed interpretation.

The renewed MIR brightening provides an additional constraint
on the multiwavelength evolution of AT~2022dyt. The available sampling does not establish whether the MIR brightening precedes or follows the second X-ray flare, and their physical association remains uncertain. Possible origins include a delayed dust response to the initial outburst, heating associated with renewed activity, or a combination of these contributions. The absence of significant contemporaneous UV/optical brightening should therefore not be interpreted as an absence of reprocessed emission. Better temporal coverage and joint modeling of the MIR, X-ray, and UV/optical observations are needed to distinguish these possibilities.

\subsection{Implications for X-ray-selected TDEs}

The distinct multiwavelength behavior of the second flare in AT~2022dyt may have implications for the interpretation of X-ray-selected TDEs. X-ray-selected TDEs exhibit a broad diversity in their UV/optical counterparts \citep{Saxton2020,Gezari2021}. In the first sample of 13 TDEs discovered by SRG/eROSITA, only four events showed an optical brightening associated with the X-ray outburst, whereas the other nine showed no evidence for optical activity \citep{Sazonov2021}. Individual X-ray-selected events also show different degrees of UV/optical emission. For example, in XMMSL2~144605.0+685735, the X-ray flux increased by a factor of $\sim20$ and subsequently declined by a factor of $\sim100$, while the optical flux remained approximately constant and the UV flux stayed nearly constant for the first $\sim400$ days before fading \citep{Saxton2019}. These observations demonstrate that a strong X-ray outburst does not necessarily have a contemporaneous optical counterpart and that the relative evolution of the X-ray, UV, and optical emission can differ substantially among TDEs.

The behavior of AT~2022dyt illustrates how the relative prominence of the UV/optical and X-ray emission can change between episodes of activity in the same source. The initial outburst exhibited prominent UV/optical emission, whereas the second X-ray flare showed no significant contemporaneous UV/optical brightening. Renewed MIR brightening was also observed during the flare, although its relation to the X-ray flare remains uncertain. The observations therefore establish
a contrast in the UV/optical response of the two episodes, while the contribution and origin of reprocessed MIR emission remain to be determined. This raises the possibility that some X-ray-selected TDEs without prominent UV/optical counterparts
are detected during a later episode of activity following an earlier disruption. 

Several X-ray-selected TDE candidates without detected optical flares exhibit MIR activity preceding or occurring near their observed X-ray maxima or detection epochs \citep{EylesFerris2025,Grotova2025}. Figure~\ref{fig:IR_TDE} compares three such candidates with AT~2022dyt. Motivated by the second X-ray flare in AT~2022dyt, one possible interpretation is that these sources also underwent multiple episodes of activity. Their MIR emission may be a dust echo of an earlier TDE outburst, whereas the eROSITA-detected X-ray emission may trace a subsequent flare. However, the sparse
temporal sampling does not establish the ordering of the true MIR and X-ray peaks in every source. Delayed X-ray emergence during a single event provides an alternative explanation.

If some X-ray-selected TDEs are analogous to the second flare of AT~2022dyt, the first X-ray detection would not necessarily mark the onset of the underlying TDE. This possibility is particularly relevant for sparse X-ray surveys, for which the temporal coverage before the X-ray discovery is often limited. In such cases, an earlier UV/optical-bright phase could have occurred between survey observations and remained undetected. The X-ray flare subsequently detected by the survey could then represent a later accretion episode or a change in the accretion and reprocessing state following the initial disruption. This interpretation is not required for the X-ray-selected TDE population as a whole, since differences in viewing angle, accretion geometry, and reprocessing efficiency can also produce intrinsically different X-ray-to-UV/optical ratios. Nevertheless, AT~2022dyt demonstrates observationally that a UV/optical-bright phase and a subsequent X-ray-bright phase can occur within the same nuclear transient. Systematic searches for earlier UV/optical activity in the archival data of X-ray-selected TDEs may therefore help determine whether a subset of these events were discovered during a later, previously unrecognized episode of the disruption.

\section{Conclusion}\label{sec:conclusion}

We have presented a multiwavelength study of AT~2022dyt, which exhibited a second X-ray flare approximately four years after its initial outburst. The second flare reached a peak X-ray luminosity of approximately
$1.92 \times 10^{43}\,\mathrm{erg\,s^{-1}}$, without significant contemporaneous UV/optical brightening. The X-ray spectra show substantial cooling during the decay, and the long XMM-Newton observation reveals significant variability on shorter timescales. A rebrightening in MIR band was also observed, although the available sampling does not establish whether it precedes or follows the second X-ray flare. 

A time-dependent accretion disk model incorporating
radiation-pressure instability can reproduce the main features of the second X-ray flare, while an rpTDE remains a viable alternative. The current observations do not uniquely distinguish these scenarios.

An important implication of AT~2022dyt is that some
X-ray-selected TDEs without significant contemporaneous UV/optical brightening may resemble its second flare. Three eROSITA-selected TDE candidates, 1eRASS~J075803.3+075526, 1eRASS~J210857.6-562835, and eRASSU~J061508.1-445921, exhibit MIR activity preceding or occurring near their observed X-ray maxima or detection epochs, without detected optical flares \citep{EylesFerris2025,Grotova2025}. Their MIR emission may be a dust echo of an earlier TDE outburst, while the eROSITA-detected X-ray emission may trace a subsequent flare, analogous to the second flare of AT~2022dyt. Although this interpretation is not unique, it illustrates that the X-ray discovery epoch need not mark the onset of the TDE. The observed diversity of TDE multiwavelength properties may therefore partly reflect different episodes of activity and evolutionary stages sampled by optical and X-ray surveys. Archival searches for earlier activity, together with long-term multiwavelength monitoring, can test this scenario.

\section{Acknowledgements}
 This work is supported by the National Key Research and Development Program of China (2023YFA1608100, 2023YFA1607903), the Strategic Priority Research Program of the Chinese Academy of Sciences (XDB0550200), the National Natural Science Foundation of China (grants 12393814,12522303,12603031,12333004, 12503017), the Fundamental Research Funds for Central Universities (WK2030000097, WK2030250127),  the Anhui Provincial Natural Science Foundation (2508085QA006), the Postdoctoral Fellowship Program of CPSF under Grant Number GZC20252096, and the Funded by China Postdoctoral Science Foundation (2025M773198). We gratefully acknowledge the support of Cyrus Chun Ying Tang Foundations. We thank the participants of the TDE FORUM (Full-process Orbital to Radiative Unified Modeling) online seminar series for their inspiring discussions. Based on observations obtained with XMM-Newton, an ESA science mission with instruments and contributions directly funded by ESA Member States and NASA. The authors thank Brad Cenko and the Swift team for approving our proposal and executing the observations. This work is based on observations obtained with the Follow-up X-ray Telescope (FXT) aboard the Einstein Probe (EP), a space mission supported by the Strategic Priority Research Program on Space Science of the Chinese Academy of Sciences, in collaboration with the European Space Agency, the Max Planck Institute for Extraterrestrial Physics, and CNES. We thank the EP Science Center, Mission Center, and Instrument Teams for their support in the ToO observations. The Wide Field Survey Telescope (WFST) is a joint facility of the University of Science and Technology of China and Purple Mountain Observatory. This research uses data obtained through the Telescope Access Program (TAP), which has been funded by the TAP member institutes. We appreciate the members of the WFST operation and maintenance team for their support. This publication makes use of data products from the Wide-field Infrared Survey Explorer, which is a joint project of the University of California, Los Angeles, and the Jet Propulsion Laboratory/California Institute of Technology, funded by the National Aeronautics and Space Administration. 
This work makes use of data from the Zwicky Transient Facility. Based on observations obtained with the Samuel Oschin Telescope 48-inch and the 60-inch Telescope at the Palomar Observatory as part of the ZTF project. ZTF is supported by the National Science Foundation under Grant No. AST-2034437 and a collaboration including Caltech, IPAC, the Weizmann Institute for Science, the Oskar Klein Center at Stockholm University, the University of Maryland, Deutsches Elektronen-Synchrotron and Humboldt University, the TANGO Consortium of Taiwan, the University of Wisconsin at Milwaukee, Trinity College Dublin, Lawrence Livermore National Laboratory, and IN2P3, France. Operations are conducted by COO, IPAC, and UW. The ZTF forced-photometry service was funded under the Heising-Simons Foundation grant \#12540303 (PI: Graham). This work has made use of data from the Asteroid Terrestrial-impact Last Alert System (ATLAS) project. The Asteroid Terrestrial-impact Last Alert System (ATLAS) project is primarily funded to search for near earth asteroids through NASA grants NN12AR55G, 80NSSC18K0284, and 80NSSC18K1575; byproducts of the NEO search include images and catalogs from the survey area. This work was partially funded by Kepler/K2 grant J1944/80NSSC19K0112 and HST GO-15889, and STFC grants ST/T000198/1 and ST/S006109/1. The ATLAS science products have been made possible through the contributions of the University of Hawaii Institute for Astronomy, the Queen’s University Belfast, the Space Telescope Science Institute, the South African Astronomical Observatory, and The Millennium Institute of Astrophysics (MAS), Chile. This publication also makes use of data products from NEOWISE, which is a project of the Jet Propulsion Laboratory/California Institute of Technology, funded by the Planetary Science Division of the National Aeronautics and Space Administration. This publication makes use of data products from the Spectro-Photometer for the History of the Universe, Epoch of Reionization and Ices Explorer (SPHEREx), which is a joint project of the Jet Propulsion Laboratory and the California Institute of Technology, and is funded by the National Aeronautics and Space Administration. 

\vspace{5mm}
\facilities{Swift, XMM-Newton, ZTF, WFST}

\software{astropy \citep{2013A&A...558A..33A,AstropyII,AstropyIII}, HEASoft \citep{arnaud1996,2014ascl.soft08004N}, Xspec \citep{Dorman2001}, Matplotlib \citep{2007CSE.....9...90H}.
          }

\appendix

\section{Light curve fitting of the optical flare}
We fit the bolometric luminosity derived with \texttt{SuperBol} \citep{Nicholl2024}
in linear luminosity space using a Gaussian rise and a power-law decline:
\begin{equation}
L_{\rm bol}(t) = L_{\rm peak}
\begin{cases}
\exp\!\left[-\dfrac{(t-t_{\rm peak})^2}{2\sigma^2}\right],
    & t \leq t_{\rm peak}, \\[6pt]
\left[1+\dfrac{t-t_{\rm peak}}{t_0}\right]^n,
    & t > t_{\rm peak}.
\end{cases}
\end{equation}
Here $L_{\rm peak}$ and $t_{\rm peak}$ are the peak luminosity and epoch,
$\sigma$ and $t_0$ are the rise and decline timescales, and $n$ is the
decline index. 

\begin{figure*}[htb]
\centering
\figurenum{A1}
\includegraphics[width=0.7\textwidth]{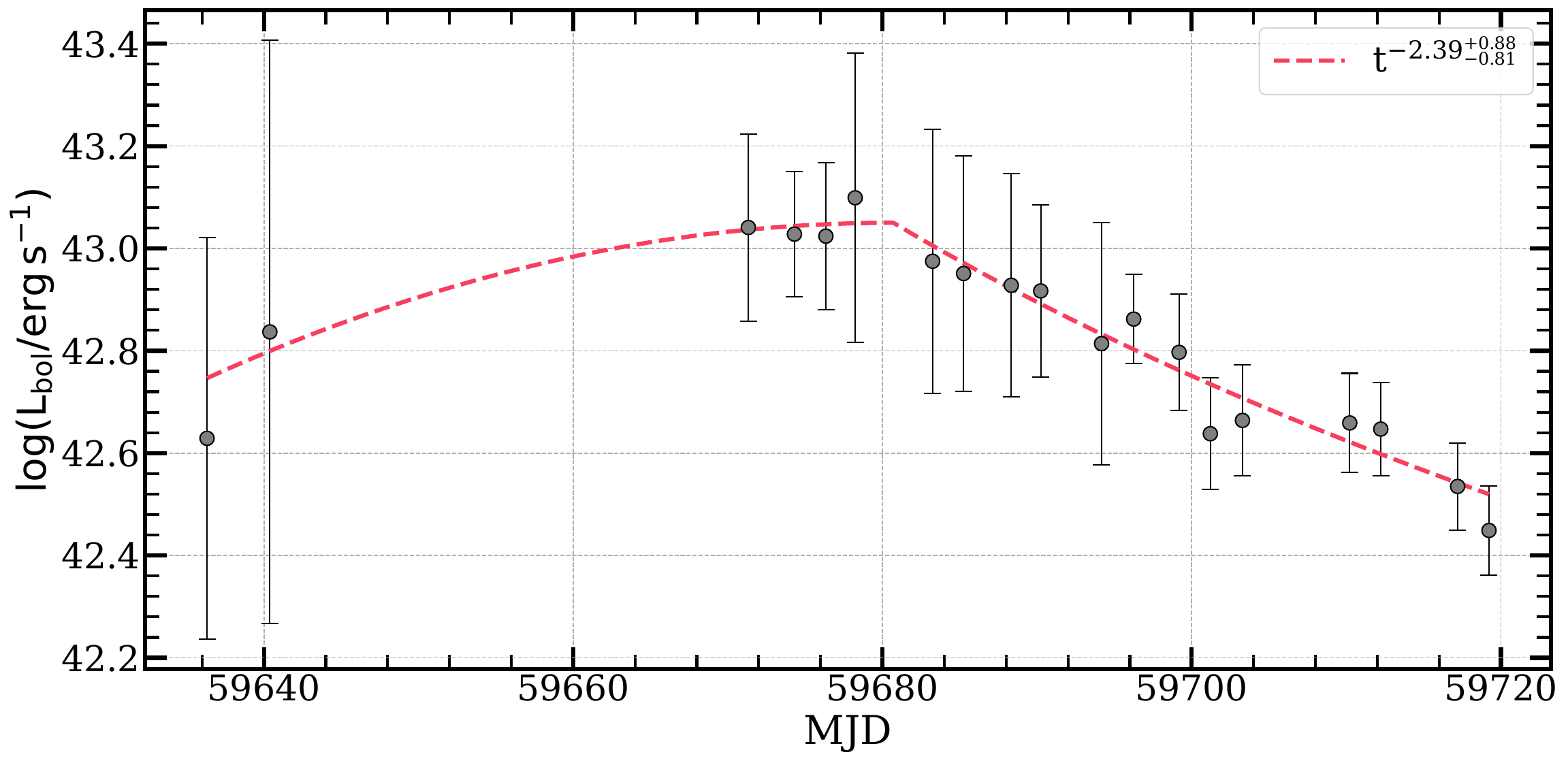}
\caption{The bolometric light curve of AT2022dyt. Both fits use a
Gaussian rise and a power-law decline, with the decline index $n$ left
free in one fit and fixed at $-5/3$ in the other. }
\label{fig:bb_fit}
\end{figure*}

\section{Light curve fitting of the second X-ray flare}\label{sec:lc_fit}

We fitted the second X-ray flare of AT~2022dyt using a continuous, three-component piecewise function, consisting of a Gaussian rise, a power-law plateau, and a subsequent power-law decline:
\begin{equation}
L_{\rm X}(t)=
\begin{cases}
A \exp\left[-\dfrac{(t-t_1)^2}{2\sigma_{\rm r}^{2}}\right],
& t \leq t_1, \\[8pt]
A \left(\dfrac{t-t_{\rm ref}}{t_1-t_{\rm ref}}\right)^{n_{\rm plat}},
& t_1 < t \leq t_2, \\[10pt]
L_2 \left(\dfrac{t-t_{\rm ref}}{t_2-t_{\rm ref}}\right)^{n_{\rm decay}},
& t > t_2,
\end{cases}
\label{eq:xray_piecewise}
\end{equation}
where
\begin{equation}
L_2 \equiv L_{\rm X}(t_2)
= A \left(\frac{t_2-t_{\rm ref}}{t_1-t_{\rm ref}}\right)^{n_{\rm plat}}
\end{equation}
is the luminosity at the transition from the plateau to the declining
phase. Its value is determined by continuity and does not introduce
an additional free parameter.

We fitted the measurements within MJD~61025--61167. The common reference time was fixed at $t_{\rm ref}=\mathrm{MJD}~61021.0265$, which serves as a temporal reference rather than a measured disruption time. The six free parameters were $A$, $\sigma_{\rm r}$, $t_1$, $t_2$, $n_{\rm plat}$, and $n_{\rm decay}$. We sampled their posterior distributions using the affine-invariant Markov chain Monte Carlo ensemble sampler implemented in \texttt{emcee} \citep{ForemanMackey2013}, adopting uniform priors within the specified parameter bounds.

\section{Short-timescale X-ray variability}\label{sec:xmmlc}

\begin{figure*}[htb]
\centering
\figurenum{C1}
\includegraphics[width=0.7\textwidth]{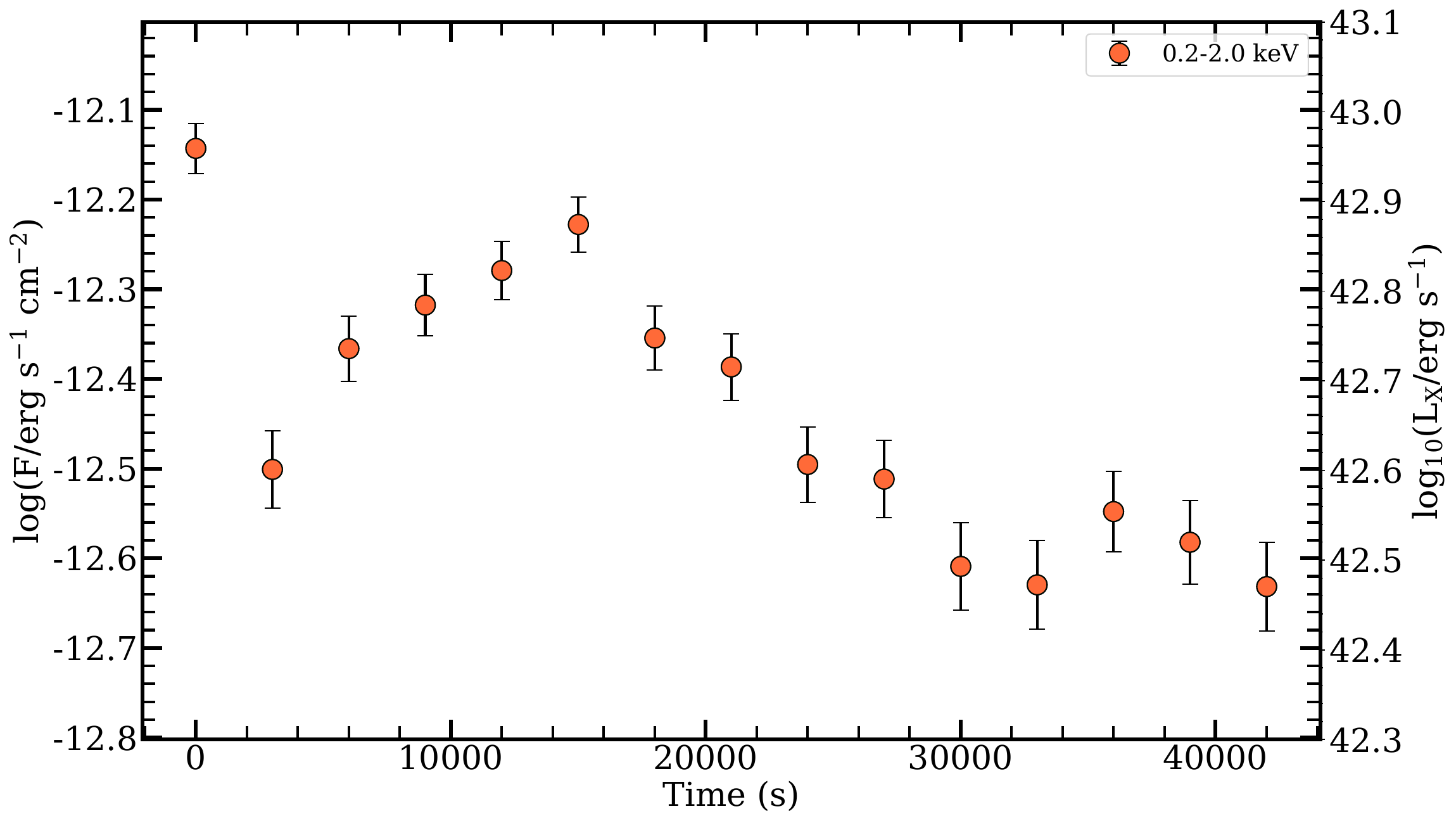}
\caption{XMM-Newton/EPIC-pn light curve of AT~2022dyt in the 0.2--2.0 keV band, binned at 3000 s.}
\label{fig:pnlc}
\end{figure*}

The long XMM-Newton exposure allows us to investigate the X-ray variability on short timescales. The 0.2--2.0 keV light curve, binned at 3000 s, is shown in Figure~\ref{fig:pnlc}. We quantified the fractional variability amplitude following \citet{Vaughan2003},
\begin{equation}
F_{\rm var}=\sqrt{\frac{S^2-\overline{\sigma_{\rm err}^2}}{\overline{x}^{2}}},
\end{equation}
where $S^2$ is the sample variance of the light curve and $\overline{\sigma_{\rm err}^2}$ is the mean squared measurement uncertainty. The uncertainty on $F_{\rm var}$ was calculated following Equation~(B2) of \citet{Vaughan2003}. For AT~2022dyt, we obtained $F_{\rm var}=0.36\pm0.02$, indicating substantial variability in the 0.2--2.0 keV band.

\section{Comparison with other TDEs}\label{sec:IR_TDE}

We compare AT2022dyt with three X-ray-selected TDE candidates without detected optical flares: 1eRASS J075803.3+075526, 1eRASS J210857.6-562835, and eRASSU J061508.1-445921.
These sources exhibit MIR activity preceding or occurring near their observed X-ray maxima or detection epochs, although the sparse sampling does not establish the ordering of the true peaks in every source. The X-ray data for J075803 are taken from \citet{EylesFerris2025}, while those for J210857 and J061508 are digitized from \citet{Grotova2025}.

\begin{figure*}[htb]
\centering
\figurenum{D1}
\includegraphics[width=0.9\textwidth]{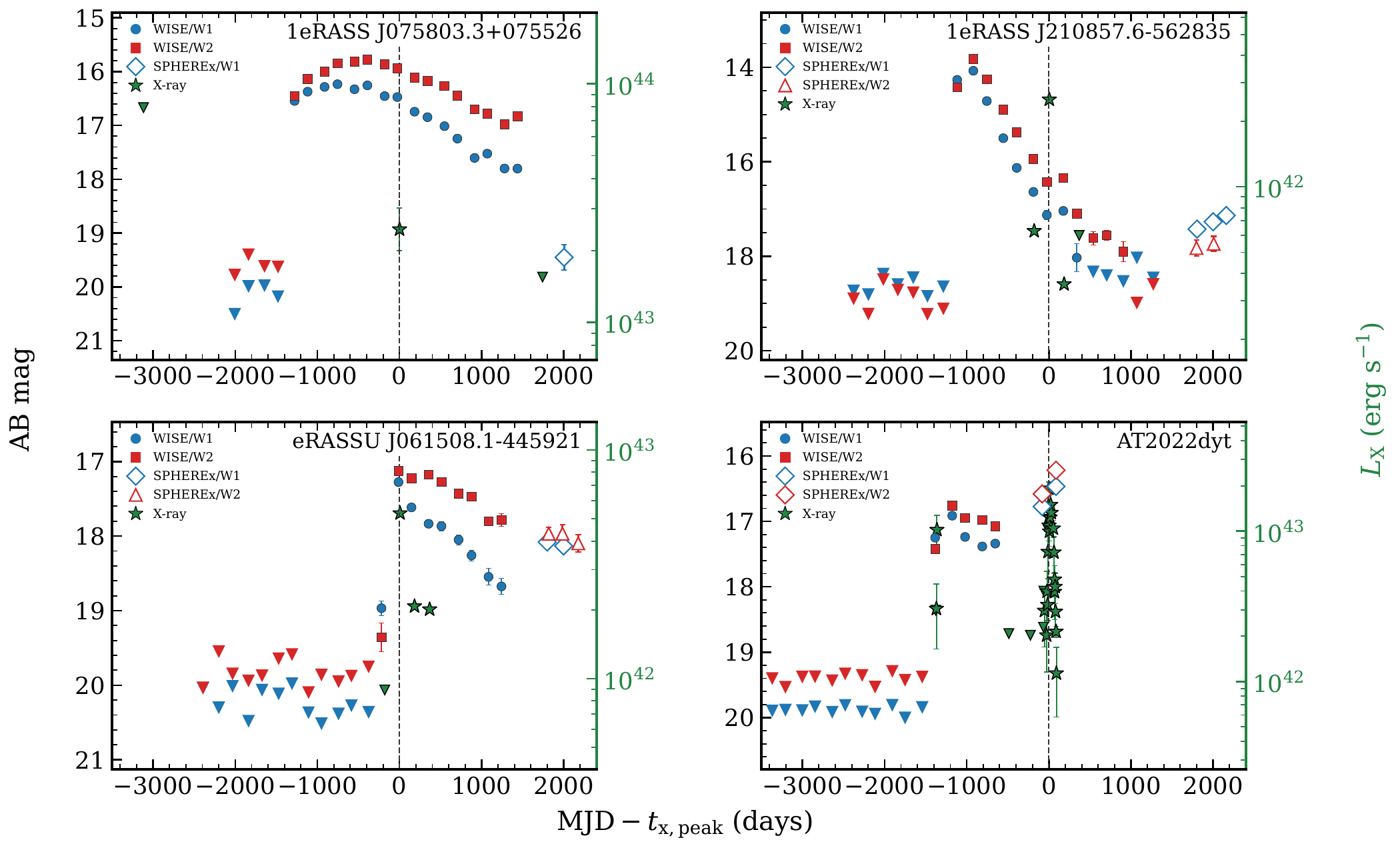}
\caption{Infrared and X-ray light curves of AT2022dyt and the three
comparison TDE candidates. Infrared AB magnitudes, corrected
for host emission and Galactic extinction, and X-ray luminosities are shown on the left and right axes, respectively. Downward triangles denote upper limits. Black dashed lines mark the observed X-ray peak or detection epoch. For AT2022dyt, the reference is the second X-ray flare
peak at MJD~61075.}
\label{fig:IR_TDE}
\end{figure*}

\bibliography{AT2022dyt}{}
\bibliographystyle{aasjournalv7.1}

\end{document}